\documentclass[
    aps,
    reprint,
    floatfix,
    superscriptaddress,
    amsmath,
    amssymb,
    longbibliography
]{revtex4-2}

\usepackage{graphicx}
\usepackage{amsthm}
\usepackage{xcolor}
\usepackage{placeins}
\usepackage{hyperref}
\definecolor{DarkGreen}{rgb}{0.1,0.5,0.1}
\definecolor{DarkBlue}{rgb}{0.1,0.1,0.5}
\hypersetup{
    colorlinks=true,
    linkcolor=black,
    citecolor=black,
    filecolor=black,
    urlcolor=black,
    pdftitle={Benchmarking and improving decoder confidence for quantum LDPC codes},
    pdfauthor={Takumi Akiyama and Keisuke Fujii},
}

\begin{document}

\title{Benchmarking and improving decoder confidence for quantum LDPC codes}

\author{Takumi Akiyama}
\email{u592165f@ecs.osaka-u.ac.jp}
\affiliation{
Graduate School of Engineering Science, The University of Osaka, 1-3 Machikaneyama, Toyonaka, Osaka 560-8531, Japan
}

\author{Keisuke Fujii}
\email{fujii@qc.ee.es.osaka-u.ac.jp}
\affiliation{
  Graduate School of Engineering Science, The University of Osaka, 1-3 Machikaneyama, Toyonaka, Osaka 560-8531, Japan
}
\affiliation{
  Graduate School of Informatics, Kyoto University, Sakyo-ku, Kyoto, 606-8501, Japan
}
\affiliation{
  Center for Quantum Information and Quantum Biology, The University of Osaka, 1-2 Machikaneyama, Toyonaka 560-0043, Japan
}
\affiliation{
  RIKEN Center for Quantum Computing (RQC), Hirosawa 2-1, Wako, Saitama 351-0198, Japan
}

\date{\today}

\begin{abstract}
Decoder confidence is useful for reducing logical error rates through post-selection. For quantum low-density parity-check (QLDPC) codes, however, the performance gap between post-selection using heuristic decoders and post-selection based on the logical gap remains unclear due to the high computational cost of obtaining the logical gap. We compute the logical gap exactly using integer linear programming and compare the post-selection performance of existing methods. In circuit-level memory simulations of the [[72, 12, 6]] bivariate bicycle code, conventional forced gap with BP-LSD and Relay-BP yields accepted-shot logical error rates approximately 18 and 11 times those obtained using the logical gap, respectively, at abort rates near 5\%. Under the same decoder parameter settings, argument reweighting (AR) outperforms conventional forced gap for both decoders. By examining candidate selection in conventional forced gap, we find that reselecting a lower-weight competing correction discards information about the baseline decoder's failure to find a minimum-weight correction. Motivated by this observation, we introduce the anchored forced gap, which retains the baseline correction and computes the signed weight difference between the lowest-weight competing candidate and the baseline. At similar abort rates, anchoring reduces accepted-shot logical error rates by factors of approximately 4.2 and 5.5 for BP-LSD and Relay-BP, respectively, achieving performance comparable to AR without additional decoding runs relative to conventional forced gap. These results demonstrate that reconsidering how heuristic decoding candidates are used for correction selection and confidence calculation can improve post-selection performance.
\end{abstract}

\maketitle
\raggedbottom

\section{Introduction}
Quantum computers have the potential to provide computational advantages over classical computers for certain problems, including integer factorization~\cite{shor1999polynomial}, quantum chemistry~\cite{aspuru2005simulated}, and quantum simulation~\cite{lloyd1996universal}.
Physical quantum hardware is inherently susceptible to decoherence and operational errors. Therefore, fault-tolerant quantum computation (FTQC), built on quantum error correction (QEC), is required to execute large-scale quantum algorithms with sufficiently low logical error rates~\cite{shor1996fault}.
A major challenge of FTQC is its substantial resource overhead: suppressing logical errors to algorithmically relevant levels generally requires encoding each logical qubit into many physical qubits.

{\color{black}
Recent advances in quantum low-density parity-check (QLDPC) code constructions and decoding algorithms have opened a path toward reducing the physical-qubit overhead. 
QLDPC codes can encode multiple logical qubits within a single code block while maintaining sparse parity checks~\cite{panteleev2022asymptotically,bravyi2024high, bhardwaj2026high}, and more accurate decoders improve logical error suppression for a given code size~\cite{roffe2020decoding, muller2025improved, beni2025tesseract, hillmann2025localized}, thereby reducing the physical resources needed to achieve a target logical error rate.
}


{\color{black}
Beyond advances in code design and decoding accuracy, the use of soft information from decoders has attracted increasing attention as a means of reducing spatial overhead. 
Such information, referred to here as decoder confidence, quantifies the reliability of a decoder's estimated correction or logical outcome~\cite{meister2024efficient,lee2026efficient, dincua2025error}. 
For example, confidence-based post-selection can substantially reduce logical error rates by selectively rejecting low-confidence runs at relatively low abort rates, thereby allowing smaller codes to achieve a target logical error rate. 
}
Such post-selection strategies have been studied in error mitigation~\cite{smith2024mitigating,dincua2025error,zhou2025error}, magic-state preparation~\cite{gidney2024magic,bombin2024fault, hoyt2026decoder, mehta2026practical}, and other offline resource-state preparation protocols~\cite{staples2026scalable}.
Another application is to adapt the processing of a logical operation to the confidence of its decoding outcome.
Examples include switching to a more accurate decoder when confidence is low~\cite{toshio2025decoder, arianna2026switch} and adjusting the number of syndrome-measurement cycles in lattice surgery~\cite{akahoshi2026runtime}.
The effectiveness of these applications depends on how accurately the reliability of a decoder output can be estimated.

A prominent approach to estimating decoder confidence is the logical gap,
also known as the complementary gap~\cite{bombin2024fault,gidney2025yoked,smith2024mitigating}.
The logical gap is defined as the difference between the two smallest log-likelihood weights of corrections belonging to distinct logical classes.
For surface codes decoded by minimum-weight perfect matching (MWPM), a competing correction with the complementary logical outcome can be obtained
efficiently by solving a modified matching problem in which the corresponding
logical parity is constrained~\cite{hutter2014efficient,bombin2024fault}.
However, for general QLDPC codes, a code block may contain multiple logical observables, and exhaustive comparative decoding over all logical classes
quickly becomes impractical.
Moreover, finding a minimum-weight correction within each logical class is computationally hard for general QLDPC decoding problems~\cite{iyer2015hardness}.

{\color{black}
Recent studies have developed confidence-based post-selection methods that build on established QLDPC decoders without exhaustively comparing all logical classes.
Lee \textit{et al.} introduced cluster-based confidence metrics derived from cluster sizes and aggregated log-likelihood ratios~\cite{lee2026efficient}.
Xie \textit{et al.} proposed argument reweighting, which assesses the stability of decoded logical outcomes under repeated decoding with modified error models~\cite{xie2026simple}.
Wills \textit{et al.} instead retained the comparison between competing logical classes, replacing exhaustive class enumeration with a baseline decoding run and one complementary-constrained run per logical observable~\cite{wills2026forced}.
Their forced-gap implementation uses the heuristic Relay-BP decoder to obtain approximate solutions to these constrained decoding problems.
}

\textcolor{black}{
Despite this progress, the performance gap between these methods and logical-gap-based post-selection remains unclear for general QLDPC codes.
Computing the logical gap is computationally demanding, as it requires solving minimum-weight decoding problems under logical constraints.
This comparison is particularly relevant to heuristic decoders such as BP-LSD~\cite{hillmann2025localized} and Relay-BP~\cite{muller2025improved}, which do not guarantee minimum-weight corrections.
Benchmarking against the logical gap therefore helps assess the potential for improving confidence-based post-selection with heuristic decoders.}

\textcolor{black}{In this work, we compute the logical gap using integer linear programming (ILP) and compare post-selection based on the logical gap with post-selection using the heuristic decoders BP-LSD and Relay-BP in a memory experiment on the $[[72,12,6]]$ bivariate bicycle code. 
At abort rates around $5\%$, conventional forced gap with BP-LSD and Relay-BP yields accepted-shot logical error rates approximately 18 and 11 times those obtained using the logical gap, respectively.}
\textcolor{black}{
Under the same decoder parameter settings, argument reweighting (AR) achieves lower accepted-shot logical error rates than conventional forced gap for both BP-LSD and Relay-BP.
To understand the weaker performance of conventional forced gap, we examine how it selects a decoding output and computes its confidence score from the candidates returned by the baseline and forced decoding runs.
}
In particular, we find decoding instances in which a forced run returns a lower-weight correction than the original baseline decoder output.
In the conventional forced gap construction, such a candidate can replace the baseline when the candidates are combined.
The resulting nonnegative gap no longer records that the baseline failed to find a minimum-weight correction.

To preserve this information, we \textcolor{black}{propose} an anchored forced gap that retains the baseline decoder output as the reference and evaluates competing candidates relative to it.
For the QLDPC decoding settings studied here, the anchored construction improves the post-selection performance of the conventional forced gap, particularly in the low-abort-rate regime, \textcolor{black}{and achieves performance comparable to AR.}
Together, the benchmark and candidate analysis show that selecting a correction and assessing its
reliability are distinct tasks when decoding is heuristic.
\textcolor{black}{We find that selecting a lower-weight candidate does not necessarily improve post-selection performance.}
Anchoring uses this distinction to improve post-selection with the candidates already available, without additional decoding runs.

\section{Preliminaries}
\subsection{Decoding problem}
\label{sec:decoding_problem}
Throughout this work, we treat the $X$- and $Z$-error components separately and present the formulation for one component.
The same notation applies to the other component.
We consider a Calderbank--Shor--Steane (CSS) stabilizer code $[[n,k,d]]$ and represent the corresponding decoding problem by a detector matrix
$H \in \mathbb{F}_2^{M \times N}$ and a logical-action matrix $A \in \mathbb{F}_2^{k \times N}$, where $M$ is the number of
detectors and $N$ is the number of elementary fault mechanisms. 
The entries of $H$ and $A$ specify which detectors and logical observables are flipped by each elementary fault mechanism, respectively.
Together with the prior fault probabilities, this representation corresponds to a detector error model (DEM)~\cite{gidney2021stim}.

\textcolor{black}{
Let $\sigma \in \mathbb{F}_2^M$ denote the observed syndrome and $f \in \mathbb{F}_2^N$ denote the actual fault configuration, satisfying
\begin{equation}
    Hf = \sigma .
\end{equation}
A valid decoder output is a correction $\hat e \in \mathbb{F}_2^N$ satisfying the same syndrome constraint,
\begin{equation}
    H\hat e = \sigma .
\end{equation}
We define the logical-observable label of a fault configuration
$e \in \mathbb{F}_2^N$ as
\begin{equation}
    \ell(e) := Ae \in \mathbb{F}_2^k .
\end{equation}
For each $i=1,\ldots,k$, $\ell_i(e)=1$ if $e$ flips the $i$-th logical observable, and $\ell_i(e)=0$ otherwise.
For a fixed syndrome, two corrections $e_1$ and $e_2$ belong to the same logical class if and only if
$\ell(e_1)=\ell(e_2)$.
Different labels indicate different logical actions.
In particular, the residual logical action after applying
$\hat e$ is $\ell(f+\hat e)=\ell(f)+\ell(\hat e)$.
Decoding is therefore logically successful if and only if
\begin{equation}
    \ell(\hat e)=\ell(f).
\end{equation}
}

Under an independent-fault model, we assign a log-likelihood weight to an error configuration $e$ as
\begin{equation}
    w(e) := \sum_{j=1}^{N} e_j \log\frac{1-p_j}{p_j},
\end{equation}
where $0<p_j<1/2$ denotes the prior probability of fault mechanism $j$, and $\log$ denotes the natural
logarithm. Fault mechanisms with zero probability are omitted.

Minimum-weight decoding selects a correction according to
\begin{equation}
    \hat e
    \in
    \operatorname*{arg\,min}_{\substack{
        e \in \mathbb{F}_2^N\\
        He=\sigma
    }}
    w(e).
\end{equation}
This optimization identifies the most likely individual error configuration consistent with the syndrome under the assumed independent-fault model.
It should be distinguished from degenerate maximum-likelihood decoding, which compares the total probabilities of logical classes rather than individual error configurations~\cite{iyer2015hardness}.

\subsection{Logical gap}
\label{sec:logical_gap}
For an observed syndrome $\sigma$ and a returned logical label $\hat\lambda=\ell(\hat e)$,
decoder confidence is ideally the posterior probability of that label,
\begin{equation}
    P_{\mathrm{corr}}(\sigma,\hat\lambda)
    := P\!\left(\lambda_{\mathrm{true}}=\hat\lambda\mid\sigma\right),
\end{equation}
where $\lambda_{\mathrm{true}}=\ell(f)$ and $\hat\lambda$ is the fixed output being assessed.
Equivalently, one may use the log-odds of this probability.

Direct evaluation of this quantity requires accounting for all error configurations consistent with the syndrome and is generally
computationally intractable. The logical gap provides a practical proxy by representing each logical class by its minimum-weight correction.
For a given syndrome $\sigma$, let
\begin{equation}
    W_{\lambda} := \min_{\substack{He=\sigma,\\ \ell(e)=\lambda}} w(e)
\end{equation}
denote the minimum weight among corrections belonging to logical class $\lambda \in \mathbb{F}_2^k$.

Let $W_1$ and $W_2$ denote the smallest and second-smallest values,
respectively, among $\{W_{\lambda}\}_{\lambda \in \mathbb{F}_2^k}$, counting distinct logical classes
even when their minimum weights are equal, with
\begin{equation}
    W_1 \leq W_2 .
\end{equation}
The logical gap is then defined as
\begin{equation}
    \Delta := W_2 - W_1 .
\end{equation}

A large logical gap indicates that the minimum-weight representatives of competing logical classes are
substantially less likely than the representative attaining $W_1$. Therefore, a large gap is used as an
indication of higher confidence in the minimum-weight decoding output.
The score omits both the probabilities of other errors within each class and the combined probability
of competing classes, so it is not the posterior log-odds of logical correctness.

A direct enumeration would determine $W_{\lambda}$ for all $2^k$ logical classes.
This exhaustive comparison can be avoided by using forced decoding, following the construction introduced by Wills \textit{et al.}~\cite{wills2026forced}.

First, an unconstrained minimum-weight decoding problem is solved to obtain a baseline correction $\hat e^{(0)}$ and its logical label
\begin{equation}
    \lambda^{(0)} := \ell\!\left(\hat e^{(0)}\right).
\end{equation}
For each logical observable $i=1,\ldots,k$, a constrained decoding problem is then solved in which the $i$-th logical outcome is forced to differ from the baseline:
\begin{equation}
    \hat e^{(i)} \in \operatorname*{arg\,min}_{\substack{ He=\sigma, \\ \ell_i(e)=1\oplus\lambda_i^{(0)}}} w(e).
\end{equation}

Every logical label different from $\lambda^{(0)}$ differs in at least one bit, so the forced problems
together cover all competing logical classes. If every run returns a minimum-weight correction for
its problem, at least one forced output attains the smallest weight among those classes. Consequently,
\begin{equation}
    W_1 = w\!\left(\hat e^{(0)}\right), \qquad W_2 = \min_{i=1,\ldots,k} w\!\left(\hat e^{(i)}\right),
\end{equation}
and the logical gap can be obtained from only $k+1$ minimum-weight decoding problems rather than by explicitly enumerating all $2^k$ logical classes.

The derivation above assumes that every run returns a minimum-weight correction.
Heuristic decoders generally return approximate solutions. Conventional forced gap selects the
lowest-weight candidate returned by these runs and compares it with the lightest candidate in a
different logical class. Section~\ref{sec:anchored_forced_gap} examines how this candidate selection
affects confidence and introduces the anchored alternative.

\subsection{Other decoder confidence metrics}
\label{sec:other_confidence_metrics}
Several alternative approaches have been proposed for estimating decoder confidence in QLDPC decoding.
In our benchmark, we consider two representative methods in addition to the logical gap and forced gap approaches described above: the cluster
log-likelihood ratio (LLR) metric proposed by Lee \textit{et al.}~\cite{lee2026efficient} and argument reweighting proposed by Xie \textit{et al.}~\cite{xie2026simple}.

\paragraph{Cluster LLR.}
Lee \textit{et al.} proposed decoder confidence metrics based on the cluster structure produced by clustering-based decoders~\cite{lee2026efficient}.
The underlying intuition is that the size and concentration of error clusters contain information about the difficulty of a decoding instance.
Let $\{C_i\}_i$ denote the disjoint clusters produced by the decoder, where $C_i$ is a set of elementary fault mechanisms,
and define the prior LLR of fault mechanism $j$ as
\begin{equation}
    \omega_j := \log\frac{1-p_j}{p_j}.
\end{equation}
The cluster LLR $\alpha$-norm fraction is defined as
\begin{equation}
    Q_{\mathrm{LLR}}^{(\alpha)} := \frac{\left[\sum_i\left(\sum_{j \in C_i}\omega_j\right)^{\alpha}\right]^{1/\alpha}}{\sum_{j=1}^{N}\omega_j}.
\end{equation}

Larger values of $Q_{\mathrm{LLR}}^{(\alpha)}$ correspond to lower decoding confidence, and post-selection is performed by rejecting instances above a chosen threshold.

In this work, we use the 2-norm fraction $Q_{\mathrm{LLR}}^{(2)}$, which is one of the principal settings evaluated in Ref.~\cite{lee2026efficient} and exhibits effective
post-selection performance across the QLDPC codes considered there.
A notable advantage of this metric is that no additional comparative decoding is required: it can be obtained from a single decoder
execution using cluster information already generated by a clustering-based decoder such as generalized union-find~\cite{delfosse2022toward}, BP-LSD~\cite{hillmann2025localized}, or BP-AC~\cite{wolanski2024ambiguity}.

\paragraph{Argument reweighting.}
Argument reweighting (AR) modifies the decoder input according to previously obtained corrections and repeats decoding under the modified error prior~\cite{xie2026simple}.
Unlike the cluster LLR, it does not directly produce a scalar confidence value.
Instead, the stability of the logical decoding outcome under reweighting is used as an acceptance criterion.

We use the ratio-test variant of argument reweighting.
Let $c_r$ denote the correction obtained in decoding round $r$, and let $p_j^{(r)}$ denote the prior probability of fault mechanism $j$ in that round, with $p_j^{(0)}=p_j$.
After each decoding round, the probabilities of fault mechanisms in the obtained correction are suppressed according to
\begin{equation}
    p_j^{(r+1)} =
    \begin{cases}
        \left(p_j^{(r)}\right)^b,
        & j\in\operatorname{supp}(c_r),\\[2mm]
        p_j^{(r)},
        & j\notin\operatorname{supp}(c_r),
    \end{cases}
\end{equation}
where $b>1$ controls the reweighting strength and $\operatorname{supp}(c_r)$ denotes the fault mechanisms present in $c_r$. In the three-round logical error criterion (3R-LEC), a shot is accepted only if all three runs return valid corrections with
\begin{equation}
    \ell(c_0) = \ell(c_1) = \ell(c_2).
\end{equation}
We adopt 3R-LEC because it is the principal multi-round setting evaluated in Ref.~\cite{xie2026simple} and
provides an effective trade-off between logical-error suppression and the number of additional decoding rounds.

Argument reweighting implicitly estimates the logical gap by testing whether suppressing the previously
found corrections makes a competing logical class preferable~\cite{xie2026simple}.
In the idealized likelihood test of Ref.~\cite{xie2026simple}, the suppression sets the gap required for
acceptance; the ratio test makes this criterion depend on the likelihood of the initial correction.
The 3R-LEC rule applies this idea to logical classes by allowing successive corrections to differ as long as
they have the same logical action.
In the implemented test, reweighting also changes the likelihoods of other corrections, so acceptance is
determined by the decoder's response rather than by directly evaluating a numerical gap.
Both AR and forced decoding therefore probe competing solutions, using modified priors and logical
constraints, respectively~\cite{wills2026forced}.

\section{Benchmarking and analysis of decoder confidence}

\label{sec:benchmarking}
\textcolor{black}{
In this section, we compare post-selection using the heuristic decoders BP-LSD and Relay-BP with post-selection based on the logical gap. 
Our goal is to quantify the differences in post-selection performance and identify room for improvement. 
Since these decoders do not guarantee minimum-weight corrections, we compute the logical gap exactly using integer linear programming (ILP) to provide a common reference.}

\textcolor{black}{
Using this reference, we evaluate existing heuristic confidence methods and analyze how conventional forced gap selects a decoding output and assigns a confidence score from the candidates returned by the baseline and forced runs.
This analysis motivates the anchored forced gap in Sec.~\ref{sec:anchored_forced_gap}, which retains the baseline correction as the reference to improve post-selection using the same candidates.
}


\begin{figure*}[t]
    \centering
    \includegraphics[width=\textwidth]{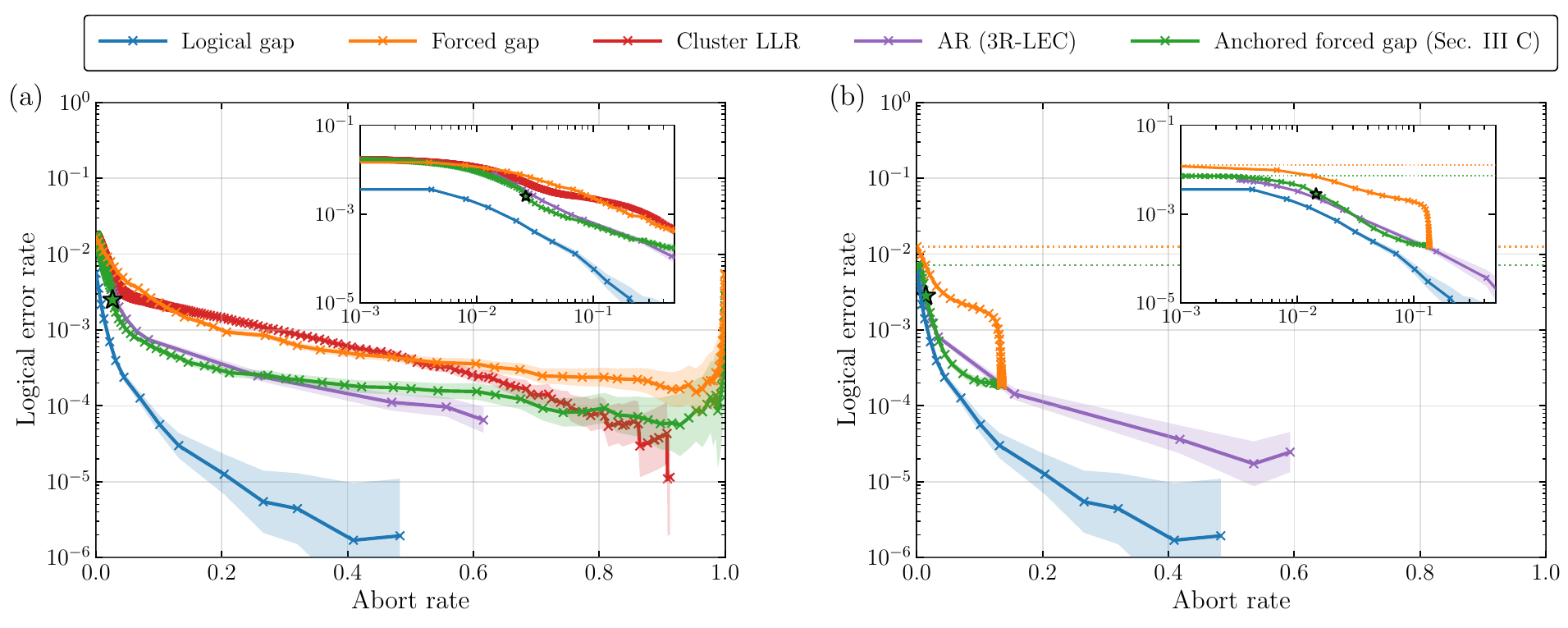}
    \caption{
    Post-selection performance for the $[[72,12,6]]$ BB code with
    (a) BP-LSD and (b) Relay-BP, using $T=d=6$ rounds, uniform circuit-level
    noise at $p=0.003$, and $10^6$ shots (Sec.~\ref{sec:setup}).
    The vertical axis gives the logical error rate among accepted shots;
    the horizontal axis gives the fraction of all shots rejected.
    For the threshold sweeps, the three gap scores are rounded to the nearest integer,
    while cluster LLR scores are rounded to five decimal places. 
    {\color{black}
    Each marker on these curves represents a distinct rounded
    score threshold, with tied shots retained together.
    Shots with scores at or above the threshold are retained
    for gap-based methods, and those at or below the threshold for cluster LLR.
    For AR, each marker represents a tested reweighting
    strength $b$ under the 3R-LEC criterion, with connecting
    lines serving as guides to the eye.
    The blue curve uses the ILP correction and the logical gap
    and is common to both panels.}
    Stars mark the anchored forced gap operating
    point that rejects shots with $\Delta_{\mathrm{AFG}}\leq 0$
    (Sec.~\ref{sec:anchored_forced_gap}).
    Insets use log-log axes, and shaded regions are $95\%$ Wilson confidence
    intervals. In (b), baseline convergence failures ($0.058\%$ of all
    shots) are counted as errors and rejected first. The dotted lines give
    the resulting error rates for the conventional and anchored forced gap
    methods. Their threshold sweeps end when only shots with a converged
    baseline but no converged competing candidate remain ($86.48\%$ of
    all shots); both methods assign these shots $+\infty$.
    }
    \label{fig:postselection}
\end{figure*}

\subsection{Setup}
\label{sec:setup}
We consider a single-basis $Z$-memory experiment on the $[[72,12,6]]$ bivariate bicycle (BB)
code~\cite{bravyi2024high}, with $T=d=6$ rounds of noisy syndrome extraction under uniform circuit-level noise at a physical error rate of $p=0.003$.
The circuit is from Ref.~\cite{gong2024toward}; circuit simulation and syndrome sampling are performed
using Stim~\cite{gidney2021stim}, with $10^6$ samples for each evaluation.

We evaluate the conventional forced gap~\cite{wills2026forced} and AR~\cite{xie2026simple} with both BP-LSD and Relay-BP, and cluster LLR~\cite{lee2026efficient} with BP-LSD.
{\color{black}
In our benchmark, Relay-BP memory-strength parameters follow Wills \textit{et al.}~\cite{wills2026forced}, while the search parameters are based on M\"uller \textit{et al.}~\cite{muller2025improved} and Xie \textit{et al.}~\cite{xie2026simple}.
Each decoding run terminates once it finds a valid correction or reaches the maximum iteration limit.
The parameter choices and their implications for decoding runtime are detailed in Appendix~\ref{app:experimental_detail}.
}

For cluster LLR, we use norm order $\alpha=2$ and execute LSD even when BP converges, so that cluster statistics are available for all shots.
For AR, we use the 3R-LEC criterion.

To obtain the logical gap \textcolor{black}{exactly} and its associated correction, we solve the minimum-weight decoding problems
in Sec.~\ref{sec:logical_gap} using ILP.
Detailed decoder parameters are given in Appendix~\ref{app:experimental_detail}.

A shot has a logical error if at least one of the $k=12$ logical outcomes in the decoded Pauli sector is incorrect.
The accepted-shot logical error rate (LER) is the fraction of accepted shots with such an error, and the abort rate is the fraction of all sampled shots that are rejected.

\begin{figure*}[t]
    \centering
    \includegraphics[width=\textwidth]{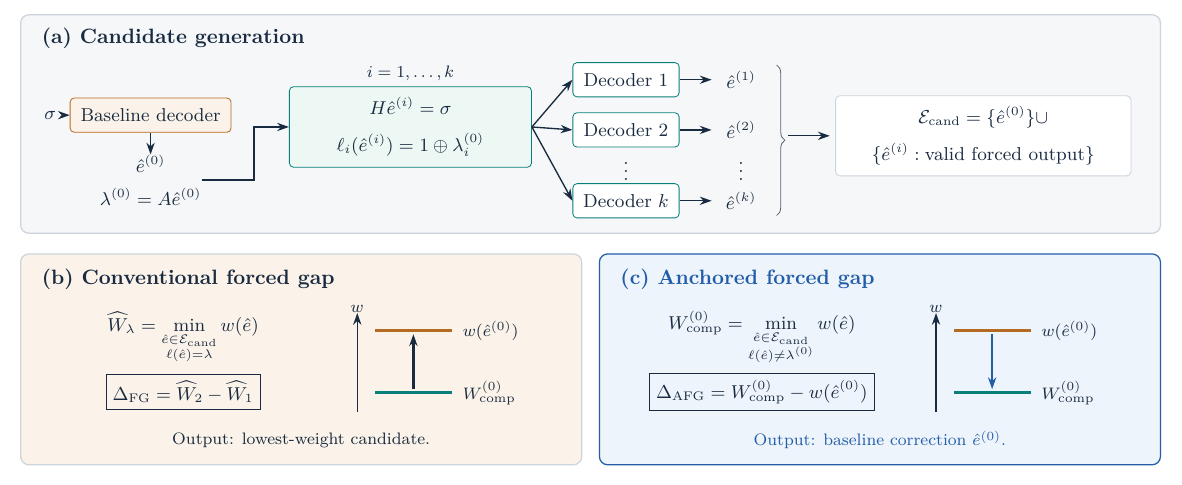}
    \caption{
    Conventional and anchored forced gap constructions from the same
    candidate corrections. The baseline run returns $\hat e^{(0)}$.
    Forced run $i\in\{1,\ldots,k\}$ constrains logical outcome $i$ to differ
    from the baseline; only returned corrections satisfying both the
    syndrome and forced logical constraints are included in
    $\mathcal{E}_{\mathrm{cand}}$.
    Conventional forced gap selects the lowest-weight candidate across the
    represented logical classes and measures the separation between the two
    lowest class weights, $\widehat W_1$ and $\widehat W_2$.
    The anchored construction retains the baseline and subtracts its weight
    from the lowest weight found in a competing class. A lower-weight
    competitor therefore produces a negative anchored gap.
    The weight diagrams are schematic examples with two candidate classes,
    not measured data.
    }
    \label{fig:workflow}
\end{figure*}

\subsection{Comparison of existing methods}
\label{sec:comparison}
{\color{black}
Figure~\ref{fig:postselection} compares post-selection using heuristic decoders with post-selection based on the logical gap.
We find substantial differences in post-selection performance for both BP-LSD and Relay-BP.
For BP-LSD [Fig.~\ref{fig:postselection}(a)], at abort rates around $5\%$, AR, cluster LLR, and conventional forced gap yield higher accepted-shot logical error rates---approximately 5.8, 12.2, and 17.7 times the rate obtained using the logical gap, respectively.
A similar performance gap is observed with Relay-BP [Fig.~\ref{fig:postselection}(b)], where both AR and conventional forced gap yield higher accepted-shot logical error rates than post-selection based on the logical gap. 
For both decoders, the performance gap generally widens at higher abort rates. For example, with Relay-BP, AR at a $41.82\%$ abort rate yields an accepted-shot logical error rate approximately $21.33$ times that obtained using the logical gap at a $40.91\%$ abort rate.

Among the evaluated methods using heuristic decoders, AR achieves the lowest accepted-shot logical error rates for both decoders at the compared abort rates.
In contrast, conventional forced gap gives error rates approximately 3.0 and 3.2 times as high as those of AR with BP-LSD and Relay-BP, respectively.

In addition to exhibiting higher overall error rates, the conventional forced-gap curve for Relay-BP exhibits a restricted abort-rate range and drops sharply near its endpoint at approximately $13.5\%$ abort.
In this benchmark setting, $86.48\%$ of all shots have a converged baseline decoding but no converged competing candidate from forced decoding,
and are therefore assigned a gap of $+\infty$.
Because the threshold sweep terminates once all finite-gap shots have been rejected, the curve cannot extend beyond an abort rate of approximately $13.5\%$.
Moreover, logical failures among the finite-gap shots are concentrated at large gap values; rejecting these shots as the threshold approaches the $+\infty$ boundary produces the steep drop near the endpoint (see Appendix~\ref{app:conditional_ler} for the gap-conditioned logical error rates).

These consistently higher error rates of conventional forced gap relative to AR and the logical gap may partly reflect the limitations of heuristic decoding. 
As discussed by Lee \textit{et al.}~\cite{lee2026efficient}, BP-LSD does not guarantee minimum-weight corrections within each logical class, so the weights of returned candidates may not accurately represent the minimum-weight separation between competing classes. Relay-BP likewise does not guarantee minimum-weight corrections.

Beyond candidate quality, how the returned corrections are used to select a decoding output and assign confidence may also affect post-selection performance.
Since heuristic decoders do not guarantee minimum-weight corrections, a forced run may find a lower-weight correction than the unconstrained baseline decoding.
Conventional forced gap selects the lowest-weight candidate among the baseline and forced runs as the decoding output and computes the gap from the weight difference to the lightest candidate in a different logical class.
If a forced candidate is selected, the resulting nonnegative gap no longer retains the information that the baseline decoding failed to find a lower-weight correction.
In the next subsection, we examine whether retaining the baseline as the reference improves post-selection using the same candidates.
}

\subsection{Anchored forced gap}
\label{sec:anchored_forced_gap}

\begin{figure*}[t]
    \centering
    \includegraphics[width=\textwidth]{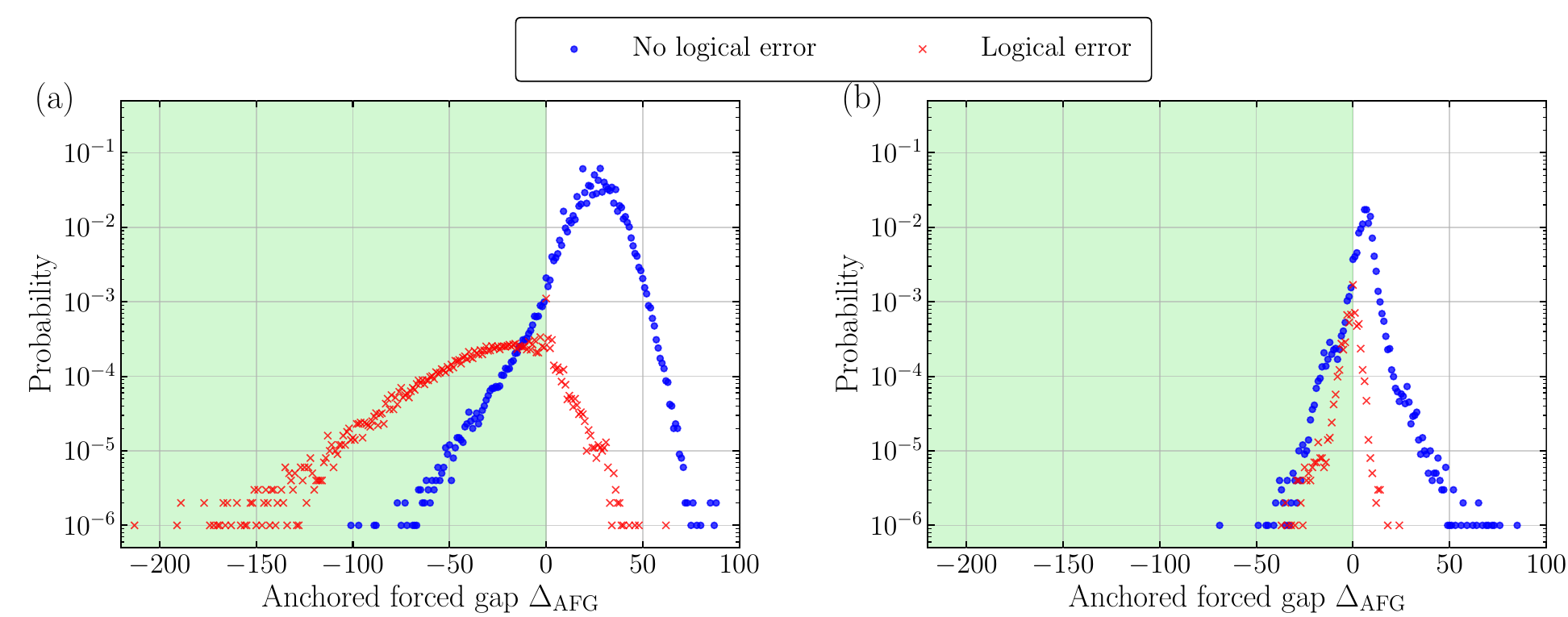}
    \caption{
    Distribution of finite anchored forced gaps for (a) BP-LSD and
    (b) Relay-BP in the setting of Sec.~\ref{sec:setup}.
    Each marker gives the number of shots with the indicated rounded gap
    and baseline decoding outcome, divided by the total number of sampled
    shots. The two series distinguish logically correct and incorrect
    baseline corrections. Gaps are rounded to integers for the plot;
    the negative-gap fractions quoted in the text are counted before
    rounding. The shaded region marks negative gap values, corresponding
    to a lower-weight correction found in a competing logical class.
    In (b), the omitted scores are $+\infty$ for shots with a converged
    baseline but no converged competing candidate ($86.48\%$ of all
    shots), and $-\infty$ for baseline convergence failures ($0.058\%$).
    }
    \label{fig:anchoredgapdist}
\end{figure*}
{\color{black}
To address the loss of baseline-failure information in the conventional formulation of forced gap, 
we consider an alternative approach---termed the \emph{anchored forced gap}---that retains the unconstrained baseline correction as both the decoding output and the reference for confidence using the same candidate set.
}

This choice preserves information specific to heuristic decoding: a forced run can find a lower-weight
correction than the unconstrained baseline run.
Such a competitor shows that the baseline search missed a lower-weight solution.
The anchored construction records this event in the sign of the gap rather than replacing the baseline
and reordering the candidates, as illustrated in Fig.~\ref{fig:workflow}.

For a valid baseline correction $\hat e^{(0)}$, let $\lambda^{(0)}=\ell(\hat e^{(0)})$ denote its logical class.
The index $i\in\{1,\ldots,k\}$ labels a forced run. Its returned correction $\hat e^{(i)}$ is valid when
$H\hat e^{(i)}=\sigma$ and $\ell_i(\hat e^{(i)})=1\oplus\lambda_i^{(0)}$.
The candidate set contains the baseline and all valid forced outputs:
\begin{equation}
    \mathcal{E}_{\mathrm{cand}}
    := \{\hat e^{(0)}\}
       \cup \{\hat e^{(i)} : \hat e^{(i)}\text{ is valid}\}.
\end{equation}
In the conventional construction, the lowest weight found in each represented
logical class is
\begin{equation}
    \widehat W_{\lambda}
    :=
    \min_{\substack{
        \hat e\in\mathcal{E}_{\mathrm{cand}}\\
        \ell(\hat e)=\lambda
    }}
    w(\hat e),
\end{equation}
and the two smallest weights from distinct logical classes,
$\widehat W_1\leq\widehat W_2$, give
\begin{equation}
    \Delta_{\mathrm{FG}}
    :=
    \widehat W_2-\widehat W_1 .
\end{equation}
The correction associated with $\widehat W_1$ is used as the decoding output.

The anchored construction retains the baseline correction. The lowest weight found among candidates in other logical classes is
\begin{equation}
    W_{\mathrm{comp}}^{(0)}
    :=
    \min_{\substack{
        \hat e\in\mathcal{E}_{\mathrm{cand}}\\
        \ell(\hat e)\neq\lambda^{(0)}
    }}
    w(\hat e).
\end{equation}
The \emph{anchored forced gap} is
\begin{equation}
    \Delta_{\mathrm{AFG}}
    :=
    W_{\mathrm{comp}}^{(0)}
    -
    w\!\left(\hat e^{(0)}\right).
\end{equation}
Unlike $\Delta_{\mathrm{FG}}$, the anchored gap is signed:
\begin{equation}
    \Delta_{\mathrm{AFG}}<0
    \quad\Longleftrightarrow\quad
    W_{\mathrm{comp}}^{(0)}
    <
    w\!\left(\hat e^{(0)}\right).
\end{equation}
A finite negative gap certifies that the baseline correction is not minimum weight.
When every baseline and forced run returns a minimum-weight correction for its decoding problem, negative
values cannot occur and both constructions give the logical gap.

For heuristic outputs, conventional forced gap is always nonnegative because it is measured from the
lowest-weight candidate class.
When a forced candidate replaces the baseline, the next-lowest-weight class can also be a forced class,
so $\Delta_{\mathrm{FG}}$ is not generally equal to $|\Delta_{\mathrm{AFG}}|$.
The two constructions can therefore produce different decoding outputs and different confidence rankings
from the same candidate set.
If the baseline converges but no valid competing candidate is returned, both scores are set to
$+\infty$, following the conventional forced gap rule~\cite{wills2026forced}.
The value $+\infty$ is an acceptance convention for missing competitors, not a probability statement.
For the anchored score, a baseline convergence failure is assigned $-\infty$ and rejected at any finite
threshold.

In the simulations, lower-weight competing candidates are found for $2.51\%$ of all BP-LSD shots and
$1.22\%$ of all Relay-BP shots, as shown by the negative-gap distributions in Fig.~\ref{fig:anchoredgapdist}.
These percentages count finite negative gaps and exclude baseline convergence failures.

{\color{black}
Figure~\ref{fig:postselection} also shows post-selection performance with anchored forced gap.
Anchored forced gap substantially improves post-selection performance over conventional forced gap for both decoders.
For instance, at an abort rate near $5\%$, using anchored forced gap reduces the accepted-shot logical error rate by factors of approximately 4.2 and 5.5 for BP-LSD and Relay-BP, respectively.
The resulting performance is comparable to that of AR, which performs best among the other methods using heuristic decoders in our benchmark.
}


To understand this improvement, we distinguish the choice of correction from the choice of shots to retain.
Before post-selection, selecting the lowest-weight candidate among the baseline and forced runs lowers the BP-LSD logical error rate from $1.78\%$ to $1.64\%$,
a relative reduction of approximately $7.74\%$, whereas it raises the Relay-BP rate from $0.78\%$ to
$1.31\%$.
For BP-LSD, the reselected output is therefore more accurate before post-selection, even though anchoring
gives the lower accepted-shot error rate.
The difference between the post-selection curves consequently requires examining the accepted sets as
well as the decoding outputs.

Appendix~\ref{app:quantitative_decomposition} separates these effects at matched abort rates using the
same baseline and forced candidates.
It measures the effect of reselection on the shots accepted by conventional forced gap and the effect of
changing the accepted set while holding the baseline decisions fixed.
At an abort rate of approximately $5\%$ among baseline-converged shots, the empirical decomposition shows
that BP-LSD gains more from the changed ranking than it loses by retaining baseline decisions.
For Relay-BP, both retaining the baseline and changing the ranking reduce the accepted-shot error rate,
with the larger contribution coming from retaining the baseline.
The gap-conditioned error rates in Appendix~\ref{app:conditional_ler} provide a complementary view of how
the reliability of each decoding output varies with its score.

\FloatBarrier
\section{Discussion}

{\color{black}
In this work, we assessed the potential to improve confidence-based post-selection for quantum LDPC codes by comparing post-selection using heuristic decoders with post-selection based on the logical gap computed using integer linear programming (ILP).
For the $[[72,12,6]]$ bivariate bicycle code, we found substantial differences in accepted-shot logical error rates between post-selection using heuristic decoders and post-selection based on the logical gap.
Among the methods evaluated with heuristic decoders, argument reweighting (AR) achieved lower accepted-shot logical error rates than conventional forced gap and cluster LLR under the decoder configurations studied here.
Examining the decoding candidates revealed that conventional forced gap can discard information about
the baseline decoder when a forced run finds a lower-weight correction.
This led us to propose anchored forced gap, which retains the baseline correction as the reference for confidence
calculation and improves post-selection using the same candidates, achieving performance comparable to AR without
additional decoding runs relative to conventional forced gap.

The remaining performance gap between post-selection using heuristic decoders and post-selection based on the logical gap may arise from three aspects of candidate-based confidence estimation:
candidate quality, competing-class search, and correction selection.
First, regarding candidate quality, heuristic decoders do not guarantee minimum-weight corrections within each logical class, so the differences between candidate weights may not accurately reflect the logical gap.
More accurate search-based decoders, such as Tesseract~\cite{beni2025tesseract} and decision-tree decoders~\cite{ott2025decision}, could provide better approximations to minimum-weight corrections in competing logical classes, thereby improving the accuracy of gap-based confidence estimates.

Even with accurate corrections, gap-based confidence estimation requires finding candidates in competing logical classes.
Forced decoding introduces additional logical constraints, which can degrade decoder performance.
As discussed by Lee \textit{et al.}~\cite{lee2026efficient}, the high-weight checks introduced by these constraints can disrupt cluster-based decoding by causing clusters to grow excessively or merge.
Such constraints may also hinder convergence in BP-based decoders, as noted by Wills \textit{et al.}~\cite{wills2026forced}.
This issue is particularly relevant to our Relay-BP results, where forced decoding frequently fails to return a competing correction.
The success of these searches may depend on the decoder parameters, which differ from those used by Wills \textit{et al.}
Possible improvements include adjusting the search budget or using additional decoding procedures, such as OSD or LSD postprocessing, or decimation, to mitigate the effect of high-weight constraints~\cite{wills2026forced}.
Alternatively, parity-push post-selection (PPPS) introduces a slack variable to replace the hard complementary parity constraint with a finite penalty on the baseline logical sector~\cite{kim2026parity}.
This keeps the baseline correction feasible in each probe, and a shot is accepted only if every probe converges to the original logical class.
Evaluating these approaches while accounting for decoding accuracy and average and tail latency remains an important direction for future work.

Once competing corrections are found, their use in selecting a decoding output and assigning confidence provides another opportunity for improvement.
Conventional forced gap selects the lowest-weight candidate from the baseline and forced runs, whereas both AR and anchored forced gap assess the original baseline correction.
Our results show that retaining this reference can improve post-selection without changing the available candidates. 
{\color{black}In concurrent work on magic state cultivation with high-rate codes,
Yu \textit{et al.}~\cite{yu2026efficient} also employ a signed forced-gap margin, using an additional
BP-OSD run constrained to the predicted logical class to obtain the reference weight.
In our study, we retain the original baseline correction as the reference and investigate how
candidate reselection affects post-selection performance.}
Although AR and anchored forced gap both evaluate the baseline correction, they differ in how they search for competing alternatives, leading to different trade-offs in search behavior and computational cost.
In AR, corrections within the original logical class can prevent reweighting from revealing a competing class, an effect discussed by Xie \textit{et al.}~\cite{xie2026simple}.
Forced decoding instead imposes a complementary logical constraint, so a successful forced run directly provides a correction in a different logical class.

These different search procedures also lead to different computational requirements.
The 3R-LEC criterion used for AR requires three sequential decoding runs, whereas anchored forced gap requires one baseline run followed by $k$ constrained runs, which can be executed in parallel.
Anchored forced gap also provides a scalar confidence score whose acceptance threshold can be varied without additional decoding.
However, forced runs may require substantial computation, particularly when they fail to converge.
The relative computational cost and latency therefore depend on the decoder configuration and available parallel resources, and require a direct comparison.

Finally, comparisons with learning-based confidence estimators~\cite{gu2026scalable,dentelski2026neural,haug2026machine} across different QLDPC codes and noise regimes would help assess the generality of these findings.
In addition, our findings warrant evaluation beyond quantum memory experiments.
Confidence-based decoder switching~\cite{toshio2025decoder, arianna2026switch} and adaptive lattice-surgery operations~\cite{akahoshi2026runtime}
are examples in which confidence estimates determine subsequent processing.
Related work on streaming soft decoding for error-detected logical measurements~\cite{aydin2026soft} further illustrates the use of confidence information during logical operations.
Evaluating anchored forced gap in such settings, including the time required to obtain a confidence estimate, would clarify its usefulness in fault-tolerant quantum computation.
}

\begin{acknowledgments}
    This work is supported by MEXT Quantum Leap Flagship Program (MEXT Q-LEAP) Grant No. JPMXS0120319794, JST COI-NEXT Grant No. JPMJPF2014, JST Moonshot R\&D Grant No. JPMJMS256E, and JST CREST JPMJCR24I3.
\end{acknowledgments}

\bibliographystyle{unsrt}
\bibliography{refs}

\clearpage
\onecolumngrid
\appendix

\section{Experimental details}
\label{app:experimental_detail}

All numerical results in Sec.~\ref{sec:benchmarking} use the single-basis
$Z$-memory circuit of the $[[72,12,6]]$ bivariate bicycle code, with
$T=d=6$ rounds of noisy syndrome extraction.  The circuit is generated using the construction of Ref.~\cite{gong2024toward}, and circuit simulation and
syndrome sampling are performed using Stim~\cite{gidney2021stim}.

We employ a uniform circuit-level noise model with physical error rate
$p=0.003$.  State-preparation and measurement outcomes are flipped with
probability $p$, each CNOT is followed by two-qubit depolarizing noise with
probability $p$, and idle qubits undergo single-qubit depolarizing noise with
probability $p$.  We generate $10^6$ shots for the numerical results.

We use the open-source \texttt{ldpc} package~\cite{roffe2022ldpcsoftware} for BP-LSD and the open-source \texttt{relay-bp} package~\cite{muller2025relaysoftware} for Relay-BP.
The decoder parameters are summarized in Table~\ref{tab:decoder_parameters}.

\begin{table}[!ht]
    \centering
    \small
    \caption{Decoder parameters used for the $[[72,12,6]]$ BB code
    simulations.}
    \label{tab:decoder_parameters}
    \begin{minipage}[t]{0.36\textwidth}
        \centering
        \begin{tabular}[t]{l|l}
            \texttt{bp\_method} & \texttt{min\_sum} \\
            \texttt{ms\_scaling\_factor} & 1.0 \\
            \texttt{max\_iter} & 30 \\
            \texttt{lsd\_order} & 0
        \end{tabular}
        \par\smallskip\textbf{(a) BP-LSD}
    \end{minipage}
    \hspace{0.025\textwidth}
    \begin{minipage}[t]{0.43\textwidth}
        \centering
        \begin{tabular}[t]{l|l}
            \texttt{gamma0} & 0.1 \\
            \texttt{gamma\_dist\_interval} & $[-0.19,0.26]$ \\
            \texttt{num\_sets} & 300 \\
            \texttt{pre\_iter} & 80 \\
            \texttt{set\_max\_iter} & 60 \\
            \texttt{stop\_nconv} & 1
        \end{tabular}
        \par\smallskip\textbf{(b) Relay-BP}
    \end{minipage}
\end{table}
{\color{black}
For Relay-BP, we use \texttt{gamma0}=0.1 and \texttt{gamma\_dist\_interval}=$[-0.19,0.26]$, following the memory-strength settings used by Wills \textit{et al.}~\cite{wills2026forced}
for the $[[72,12,6]]$ BB code. The search parameters are \texttt{num\_sets}=300, \texttt{pre\_iter}=80, \texttt{set\_max\_iter}=60, and \texttt{stop\_nconv}=1, following the search configuration used by Xie \textit{et al.}~\cite{xie2026simple}.}
Here, \texttt{num\_sets} limits the number of relay legs, while \texttt{stop\_nconv} specifies the number of valid corrections sought before terminating the search.
In contrast, Wills \textit{et al.} use \texttt{stop\_nconv}=100, with \texttt{num\_sets}=1201 for baseline decoding and 25 for forced decoding.

Increasing the search budget can improve the chance of finding valid corrections and potentially yield higher-quality candidates, but may also increase decoding time.
This trade-off is relevant when confidence estimates are used to make post-selection decisions or control subsequent adaptive operations based on the confidence score.
For example, a long decoding response time can delay the decision to accept a prepared state or proceed with a conditional operation~\cite{toshio2025decoder,akahoshi2026runtime}.
Furthermore, insufficient sustained decoding throughput can lead to a backlog of unprocessed syndrome data~\cite{toshio2025decoder,caune2026demonstrating}.
We therefore adopt published search parameters with decoding runtime in mind, rather than increasing the search budget solely to improve candidate quality.

For cluster LLR~\cite{lee2026efficient}, we use BP-LSD with norm order
$\alpha=2$, corresponding to the normalized cluster LLR 2-norm defined in
Sec.~\ref{sec:other_confidence_metrics}.

For argument reweighting~\cite{xie2026simple}, we use the ratio-test variant
with the three-round logical error criterion (3R-LEC) for both decoders.
The three rounds comprise one baseline decode and two reweighted decodes.
The parameter $b>1$ controls the reweighting strength, with larger values
more strongly suppressing faults in the preceding correction.  We use
$b\in\{1.000001,\allowbreak 1.00001,\allowbreak 1.0001,\allowbreak
1.001,\allowbreak 1.005,\allowbreak 1.01,\allowbreak 1.025,\allowbreak
1.05,\allowbreak 1.075,\allowbreak 1.1,\allowbreak 1.25,\allowbreak
1.5,\allowbreak 1.75,\allowbreak 2.0\}$.


\section{Logical error rate conditioned on the gap}
\label{app:conditional_ler}

We examine whether larger gap values correspond to lower logical error rates, using the circuit and
decoder settings of Appendix~\ref{app:experimental_detail}.
Figure~\ref{fig:appendix_conditional_ler} compares the logical gap with the conventional forced gap for
BP-LSD and Relay-BP. For each method, a shot is counted as a logical error when that method's correction
has a different logical action from the sampled fault configuration.
We use the ILP correction when evaluating the logical gap and the reselected correction for each
forced gap curve.

We round the gap to the nearest integer $g$ and calculate the fraction of logical errors within each
bin, with $95\%$ Wilson confidence intervals.
An empirical sigmoid fit to the logical gap data over $0\leq g\leq14$ gives
\begin{equation}
    q_{\mathrm{fit}}(g)=\frac{1}{1+\exp(0.89203g-0.03764)}.
    \label{eq:appendix_gap_fit_result}
\end{equation}

\begin{figure}[!htbp]
    \centering
    \includegraphics[width=0.53\textwidth]{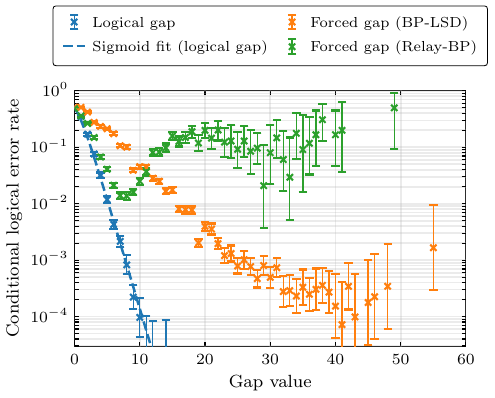}
    \caption{Gap-conditioned logical error rates for the $[[72,12,6]]$
    BB code at $p=0.003$ under circuit-level noise.
    Each point gives the fraction of logical errors in a bin of gaps
    rounded to the nearest integer. The curves use the ILP correction
    for the logical gap (blue), and the reselected corrections for
    BP-LSD forced gap (orange) and Relay-BP forced gap (green).
    Bars are $95\%$ Wilson confidence intervals; the dashed curve is the
    empirical fit in Eq.~\eqref{eq:appendix_gap_fit_result}.
    The displayed range is $0\leq g\leq60$, with zero-error bins omitted
    from the logarithmic plot. All ILP and BP-LSD shots have finite gaps.
    The Relay-BP curve includes the $13.46\%$ of shots with both a
    converged baseline and a converged competing candidate. Baseline
    convergence failures ($0.058\%$) and shots assigned $+\infty$ because
    no forced run returns a valid competing candidate ($86.48\%$) are excluded.}
    \label{fig:appendix_conditional_ler}
\end{figure}

The error rate conditioned on the logical gap decreases over the fitted range.
At small finite gaps, the conditional error rate for Relay-BP forced gap lies close to that obtained
using the logical gap, whereas BP-LSD requires larger gap values to reach comparable conditional error rates.
This agreement suggests that Relay-BP provides useful confidence information in the low-gap region.
One possible explanation is that both its baseline and competing searches more often find corrections
close to the minimum weight in this region. This interpretation is consistent with the lower baseline
error rate and the AR comparison in Sec.~\ref{sec:comparison}.

At larger finite gaps, the empirical conditional error rates turn upward for both heuristic decoders,
with the increase more pronounced for Relay-BP.
For Relay-BP, the plotted curve is restricted to shots with at least one converged competing candidate;
shots with no converged competitor are assigned $+\infty$ and excluded.
Among these plotted shots, only forced runs that return valid corrections contribute candidates to the weight comparison.
This incomplete sampling of competing corrections is a possible contributor to the loss of a monotone
relation between gap and reliability.
Thus, the usefulness of the score near small gaps does not imply that larger finite scores always
identify more reliable outputs. Appendix~\ref{app:quantitative_decomposition} examines the associated
post-selection performance by separating changes in the decoding output from changes in shot ranking.

\FloatBarrier
\par\penalty0
\begin{samepage}
\section{Hard-output reselection and confidence ranking}
\label{app:quantitative_decomposition}

Conventional and anchored forced gap post-selection differ in both the correction returned and the
shots retained. Their post-selection curves therefore combine changes in decoding accuracy with changes
in confidence ranking. To quantify these contributions, we reconstruct both strategies from the same
stored baseline and forced candidates and compare them at equal accepted-shot counts.
We first decompose the resulting error-rate difference, then examine the forced candidates associated
with the decoder-dependent effect of reselection.

\subsection{Matched-abort decomposition}
\label{app:matched_abort}

We restrict the comparison to shots with valid baseline corrections, so that both decoding choices are
defined. These comprise all BP-LSD shots and $99.94\%$ of Relay-BP shots.
The notation used below refers to this baseline-converged sample:

\begin{center}
\small
\begin{tabular}{@{}p{0.27\textwidth}p{0.69\textwidth}@{}}
\hline
Notation & Meaning \\
\hline
$N_{\mathrm{elig}}$ & Number of shots with a valid baseline correction. \\[3pt]
$Y_0$, $Y_*$ & Per-shot values equal to $1$ if the baseline or reselected correction, respectively,
has a logical error, and $0$ otherwise. \\[3pt]
$r$, $n_r$, $a_r$ & Abort fraction within the baseline-converged sample, common number of accepted
shots, and accepted fraction $a_r=n_r/N_{\mathrm{elig}}=1-r>0$, respectively. \\[3pt]
$A_{\mathrm{FG}}(r)$, $A_{\mathrm{AFG}}(r)$ & Per-shot values equal to $1$ if the shot is among the
$n_r$ highest-scoring shots under the respective method, and $0$ otherwise. \\[3pt]
$\langle\cdot\rangle$ & Empirical mean over the $N_{\mathrm{elig}}$ baseline-converged shots. \\
\hline
\end{tabular}
\end{center}
\end{samepage}

For each comparison, we keep the same number $n_r$ of highest-scoring shots under each method.
We use unrounded scores and break ties by batch and shot index, without using the logical-error outcomes.
The reported $r=1-n_r/N_{\mathrm{elig}}$ is the attained abort rate after choosing an integer accepted count.
For Relay-BP, the corresponding abort fraction among all sampled shots is $0.000575+0.999425r$.
Shots with a converged baseline but no converged forced candidate remain eligible, with both scores
set to $+\infty$.

The numerators below give the fractions of eligible shots that are both accepted and logically
incorrect. Dividing by the common accepted fraction gives the accepted-shot error rates:
\begin{equation}
    L_{\mathrm{FG}}(r)=\frac{\langle Y_* A_{\mathrm{FG}}(r)\rangle}{a_r},
    \qquad
    L_{\mathrm{AFG}}(r)=\frac{\langle Y_0 A_{\mathrm{AFG}}(r)\rangle}{a_r}.
\end{equation}
To separate the two choices, consider an intermediate procedure that uses the conventional forced gap
accepted set but returns the baseline correction. Its error rate is
$\langle Y_0 A_{\mathrm{FG}}(r)\rangle/a_r$.
Comparing conventional forced gap with this procedure changes only the correction; comparing this
procedure with anchoring changes only the accepted set.
Adding and subtracting its error rate gives the finite-sample identity
\begin{align}
    L_{\mathrm{FG}}(r)-L_{\mathrm{AFG}}(r)
        &=D_{\mathrm{decision}}(r)+D_{\mathrm{ranking}}(r),
        \label{eq:appendix_decomposition}\\
    D_{\mathrm{decision}}(r)
        &=\frac{\langle (Y_*-Y_0)A_{\mathrm{FG}}(r)\rangle}{a_r},\\
    D_{\mathrm{ranking}}(r)
        &=\frac{\langle Y_0[A_{\mathrm{FG}}(r)-A_{\mathrm{AFG}}(r)]\rangle}{a_r}.
\end{align}
Reselection improves decoding on the conventional forced gap accepted set when
$D_{\mathrm{decision}}<0$. Anchored ranking improves the reliability of the accepted baseline outputs
when $D_{\mathrm{ranking}}>0$.
The two effects can oppose each other; their sum gives the observed post-selection advantage of anchoring.
This split is defined using the chosen intermediate procedure: a different intermediate procedure
can reallocate the two contributions, but does not change their sum.

\begin{figure}[!tb]
    \centering
    \includegraphics[width=\textwidth]{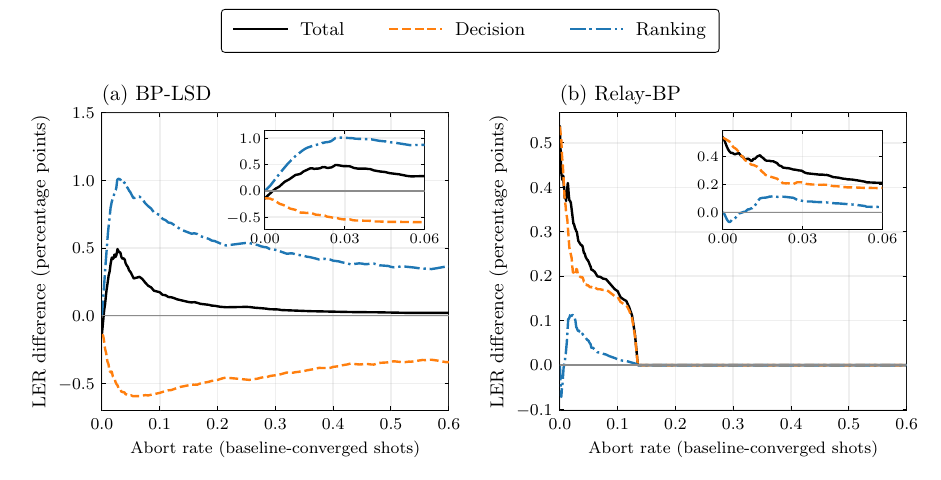}
    \caption{Decomposition of the post-selection error-rate difference for
    (a) BP-LSD and (b) Relay-BP at matched accepted-shot counts.
    Black curves show $L_{\mathrm{FG}}-L_{\mathrm{AFG}}$; orange dashed
    and blue dash-dotted curves show the decision and ranking contributions
    in Eq.~\eqref{eq:appendix_decomposition}. Differences are expressed in
    percentage points. Anchoring gives a lower error rate where the total
    is positive. Insets show $0\leq r\leq0.06$; the panels use different
    vertical scales. Abort rates are measured among baseline-converged
    shots. Unrounded scores are used, and ties, including $+\infty$, are
    split by batch and shot index to match the accepted counts.
    This count-matched comparison is distinct from the threshold sweeps
    in Fig.~\ref{fig:postselection}, which retain ties together.}
    \label{fig:appendix_decomposition}
\end{figure}

For BP-LSD, the gain from changing the accepted set outweighs the benefit of reselection at $r=0.05$
[Fig.~\ref{fig:appendix_decomposition}(a)]. The empirical decision and ranking contributions are
$-5.87\times10^{-3}$ and $9.08\times10^{-3}$, respectively, giving a total difference of
$3.20\times10^{-3}$. The corresponding error rates are $L_{\mathrm{FG}}=4.19\times10^{-3}$ and
$L_{\mathrm{AFG}}=9.83\times10^{-4}$.

\par\penalty0
\begin{samepage}
For Relay-BP, both retaining the baseline and changing the ranking reduce the accepted-shot error rate
[Fig.~\ref{fig:appendix_decomposition}(b)]. At the available abort rate closest to $0.05$, the empirical
decision and ranking contributions are $1.78\times10^{-3}$ and $5.42\times10^{-4}$, respectively.
The corresponding rates are $L_{\mathrm{FG}}=2.72\times10^{-3}$ and $L_{\mathrm{AFG}}=3.99\times10^{-4}$.
Retaining the baseline contributes more than changing the ranking at this operating point.
\par
\end{samepage}

For Relay-BP, the two strategies become identical after all finite-gap shots have been rejected,
at $r\simeq13.47\%$ of the baseline-converged sample. Only shots scored $+\infty$ then remain,
with the same baseline corrections under both methods. Further rejection splits this equal-score
group using the common tie-breaking rule and provides no additional confidence-based discrimination.
The matched accepted counts and tie convention also distinguish the operating points in this appendix
from the threshold-sweep points quoted in the main text.

\subsection{Decoder dependence of candidate reselection}
Reselection reduces the error rate before post-selection for BP-LSD but increases it for Relay-BP,
despite choosing the lowest-weight candidate in both cases.
To examine this difference, we first distinguish candidates that correct baseline logical errors from
those that introduce them, then compare the associated Relay-BP searches.
A shot is \emph{rescued} when reselection changes an incorrect baseline output to a correct one,
$(Y_0,Y_*)=(1,0)$, and \emph{broken} when it changes a correct output to an incorrect one,
$(Y_0,Y_*)=(0,1)$.

Table~\ref{tab:appendix_reselection} shows that BP-LSD rescues more shots than it breaks, reducing the
error rate by $7.74\%$ relative to the baseline. Relay-BP breaks approximately $2.70$ times as many shots
as it rescues, increasing the error rate by $74.68\%$ among baseline-converged shots.
Including baseline convergence failures as errors gives the main-text Relay-BP rates of $0.78\%$
for the baseline and $1.31\%$ after reselection.

\par\penalty0
\begin{samepage}
Table~\ref{tab:appendix_relay_diagnostics} characterizes the forced candidates selected on rescued
and broken Relay-BP shots. The reduction in correction weight is the baseline weight minus the weight
of the selected forced candidate, equal to $-\Delta_{\mathrm{AFG}}$ on these reselected shots.
Its median is $2.74$ in both groups.
The selected forced runs require substantially more iterations for broken shots than for rescued shots, with median iteration counts of $1{,}486$ and $50$, respectively. 
The fraction converging within $100$ iterations is also lower for broken shots ($14.52\%$) than for rescued shots ($58.34\%$). Exactly one of the 12 forced runs converged on 19 of 3,164 rescued shots ($0.60\%$) and 1,209 of 8,531 broken shots ($14.17\%$).
\par
\end{samepage}

\begin{table}[!htbp]
    \centering
    \small
    \setlength{\tabcolsep}{8pt}
    \renewcommand{\arraystretch}{1.12}
    \caption{Changes in decoding correctness under reselection, before
    post-selection. Outcome pairs $(Y_0,Y_*)$ give the logical-error status
    of the baseline and reselected corrections: $1$ denotes an error and
    $0$ a correct logical output. The first two rows are percentages of all
    sampled shots; the four outcome rows and both LERs use the
    baseline-converged sample. The LER change is the conventional minus the
    anchored LER, expressed in percentage points; the last row is their
    dimensionless ratio. Rates and ratios are calculated before rounding.
    Shots wrong under both methods may still change logical class; the
    table counts changes in correctness, not all changes in class.}
    \label{tab:appendix_reselection}
    \begin{tabular}{lrr}
        \hline
        Quantity & BP-LSD & Relay-BP \\
        \hline
        Eligible shots & $100\%$ & $99.94\%$ \\
        Excluded baseline failures & $0\%$ & $0.058\%$ \\
        Both correct $(0,0)$ & $97.19\%$ & $98.43\%$ \\
        Rescued $(1,0)$ & $1.17\%$ & $0.32\%$ \\
        Broken $(0,1)$ & $1.03\%$ & $0.85\%$ \\
        Both wrong $(1,1)$ & $0.61\%$ & $0.40\%$ \\
        Change in LER (percentage points) & $-0.14$ & $+0.54$ \\
        \hline
        Anchored LER & $1.78\%$ & $0.72\%$ \\
        Conventional forced gap LER & $1.64\%$ & $1.26\%$ \\
        Conventional / anchored LER & $0.923$ & $1.75$ \\
        \hline
    \end{tabular}

    \vspace{1em}

    \caption{Properties of the selected forced candidates on rescued and
    broken Relay-BP shots. The columns summarize the 3,164 rescued and
    8,531 broken shots, respectively. The reduction in correction weight is
    $w(\hat e^{(0)})-W_{\mathrm{comp}}^{(0)}=-\Delta_{\mathrm{AFG}}$.
    Iteration counts refer to the forced run that returned the selected
    candidate. The last row gives the percentage of shots within each group
    for which exactly one of the 12 forced runs returned a valid correction;
    the other 11 returned none. It counts converged runs, not distinct logical classes.}
    \label{tab:appendix_relay_diagnostics}
    \begin{tabular}{lrr}
        \hline
        Quantity & Rescued & Broken \\
        \hline
        Median reduction in correction weight & $2.74$ & $2.74$ \\
        Median iterations of the selected forced run & $50$ & $1{,}486$ \\
        Selected forced run converged within 100 iterations & $58.34\%$ & $14.52\%$ \\
        Only one of 12 forced runs converged & $0.60\%$ & $14.17\%$ \\
        \hline
    \end{tabular}
\end{table}
\FloatBarrier

Under the fixed decoder settings, harmful reselection is associated with longer selected forced searches
and a higher fraction of shots for which only one of the 12 forced runs converges.
In the tested configuration, \texttt{stop\_nconv=1} ends each forced search after its first valid solution.
The selected candidate is therefore the lowest-weight correction among the returned candidates,
not necessarily a minimum-weight representative of its logical class.
For this Relay-BP configuration, retaining the baseline gives the lower error rate before post-selection,
and the forced candidates remain useful for deciding which baseline outputs to reject.

\end{document}